\documentclass[runningheads]{llncs}

\usepackage[T1]{fontenc}
\usepackage{graphicx}
\usepackage{amsmath,amssymb}
\usepackage{hyperref}
\usepackage{lmodern}
\usepackage[final,protrusion=true,expansion=false]{microtype}
\usepackage{xspace}
\usepackage{booktabs}
\usepackage{url}
\usepackage{cite}

\hypersetup{
  colorlinks=true,
  linkcolor=black,
  citecolor=black,
  urlcolor=blue
}

\newcommand{\Forward}{\textsf{Forward}\xspace}
\newcommand{\Inverse}{\textsf{Inverse}\xspace}
\newcommand{\SPIP}{\textsc{SPIP}\xspace}
\newcommand{\HFKR}{\textsc{HFKR}\xspace}
\newcommand{\IFS}{\textsc{IFS}\xspace}
\newcommand{\Lsystem}{L-system\xspace}
\newcommand{\Lsystems}{L-systems\xspace}
\newcommand{\negl}{\mathsf{negl}}

\spnewtheorem{definitionx}{Definition}{\bfseries}{\itshape}

\begin{document}

\title{Iterated Generative Grammars as Cryptographic Keys: A Non-Algebraic Post-Quantum Symmetric Scheme Anchored on Symbolic Path Inversion\thanks{Preprint. Accepted at the Workshop QUANTUM (Quantum-Safe Technologies: Foundations for Quantum Blockchains and Beyond), co-located with the 8th International Congress on Blockchain and Applications (BLOCKCHAIN'26), Universit\`a di Napoli Federico II, Naples, Italy, 21--23 October 2026; to appear in the proceedings, Springer Lecture Notes in Networks and Systems (LNNS). This is the authors' version submitted for review, with minor corrections; it does not include the changes made after peer review.}}

\titlerunning{Iterated Generative Grammars as Cryptographic Keys}

\author{Filippo A. Pretolani\inst{1} \and Francesco Maria De Collibus\inst{2}}

\authorrunning{F. Pretolani and F. M. De Collibus}

\institute{Independent researcher, Italy. \email{}
\and
Independent researcher, Switzerland. \email{}}

\maketitle

\begin{abstract}
We propose a symmetric encryption scheme whose key is neither an integer nor a lattice vector, but an \emph{iterated generative grammar}: a parametric discrete dynamical system $F_\theta:X\to X$ whose orbits exhibit a stable fractal attractor of non-integer dimension. Plaintexts are masked by the iterated orbit $\{F_\theta^n(x_0)\}_n$; legitimate decryption is linear in message length, while an adversary observing only ciphertext faces the inverse problem of grammatical inference from sampled orbits. We state this asymmetry as a forward-easy / inverse-hard hypothesis and anchor a conservative security claim to a recent non-algebraic hardness assumption - the \textsc{Symbolic Path Inversion Problem} (\SPIP) of Bouke (2025), proved $\#$P-hard and PSPACE-hard, together with its key-recovery extension \HFKR - which covers exactly the subclass of contractive affine \IFS over $\mathbb{Z}^2$. We then map five candidate families of iterated grammars (complex polynomial iteration, \IFS, stochastic \Lsystems, cellular automata, expanding toral maps) against five selection criteria, distinguishing the case where security reduces directly to \SPIP from the cases where it rests on independent hardness conjectures rooted in classical grammatical inference. We separate three epistemic levels: an operational definition (A), a reducible security thesis for the contractive subclass \IFS (B), and a falsifiable research program for the remaining families (C). The proposal is explicitly distinguished from the Alvarez--Li critique of chaos-based cryptography. Our scheme places the key in a combinatorially high-dimensional space of programs, where chaos-based schemes leak low-dimensional dynamical parameters. We present an original pilot toy model on family C (a deterministic context-free \Lsystem cipher with a known-plaintext brute-force attacker), in which the ratio of attack time to encryption time is measured up to about 5 orders of magnitude and extrapolated to more than 16. We close with three open priority problems: extending the pilot to stochastic productions and smarter attackers, a reduction in hardness for stochastic context-free \Lsystems, and a metric characterization of the proximity \IFS addressing the gap left open by \HFKR.

\keywords{Post-quantum cryptography \and Symmetric encryption \and Iterated function systems \and Grammatical inference \and Fractal attractors \and Symbolic Path Inversion Problem \and Non-algebraic hardness.}
\end{abstract}

\section{Introduction}\label{sec:intro}

Modern public-key cryptography is, in its majority, \emph{algebraic}: keys live in a number ring (RSA \cite{RSA1978}), an elliptic-curve group, a lattice (Kyber, Dilithium) \cite{Regev2005}, or an isogeny graph; security reduces to a structured search problem in that algebraic object. The post-quantum transition has not changed this paradigm, but has only shifted it, from factoring and discrete log to module-LWE and short-vector problems. The persistent algebraic substrate is also their persistent vulnerability surface: lattice reduction (LLL/BKZ) and quantum algorithms have repeatedly reshaped the landscape of broken assumptions.

In the literature \cite{Bouke2025a,Bouke2025b}, a different question is now posed: can cryptographic hardness be derived from \emph{non-algebraic} objects, whose security is combinatorial and dynamic?
Bouke's \emph{Symbolic Path Inversion Problem} (\SPIP) is the first candidate of this type with an anchoring based on complexity theory. 
Bouke demonstrates that the recovery of symbolic trajectories generated by contractive affine maps with limited rounding noise on $\mathbb{Z}^2$ is simultaneously $\#$P-hard and PSPACE-hard, with a quantum analysis showing that the Grover-type search offers no practical advantage due to the ambiguity of the oracle and the instability of the verification \cite{Bouke2025a}. 
A complementary article \cite{Bouke2025b} develops an initial key recovery device, \HFKR, on \SPIP by hashing the symbolic trajectories into fixed-length keys and empirically confirms the fractal nature of the trajectories with a box-counting dimension that stabilizes near $D\approx 1.06$.

This paper takes \SPIP/\HFKR as the formal anchor for a broader proposal: that \emph{iterated generative grammars as a whole} are a candidate key space for symmetric cryptography, with security stemming from the intractability of inverse grammatical inference from observed orbits. We propose a symmetric scheme parametrised over such grammars, study the forward-easy / inverse-hard asymmetry underlying its security, and produce a taxonomy of five candidate families. For contractive \IFS over $\mathbb{Z}^2$ the security reduces directly to \SPIP and inherits the hardness proved by Bouke; for the other four families (complex polynomial iteration, stochastic \Lsystems, cellular automata, expanding toral maps) the reduction is open and we state precisely what is theorem, what is reducible conjecture, and what is research programme. The paper is positioned as an \emph{extension} of the programme opened by \cite{Bouke2025a,Bouke2025b} and takes up the invitation formulated in the closing remarks of \HFKR \cite{Bouke2025b}: ``optimising symbolic encodings through grammar-based or fractal-aware schemes could enhance both key density and implementation efficiency''.

\paragraph{Scope and limits.} The claim made here is narrower than full post-quantum security beyond the contractive \IFS subclass; we do not claim anything at the physical level regarding coherence, dissipative quantum systems, or QFT (any heuristic motivation of this type belongs to an external research program and is not invoked in any security argument); the pilot in Section~\ref{sec:toy} is a level A demonstrator, not a security proof. 
\SPIP and \HFKR are in themselves very recent results (May-June 2025) that have not yet been subjected to the scrutiny of the community that has consolidated RSA \cite{RSA1978} or lattice schemes over decades; this risk is made explicit in Section~\ref{sec:anchor}.
 
The reverse inference difficulty on which our scheme is based is distinct from the algebraic difficulty underlying today's quantum-secure candidates (lattices, codes, isogenies, multivariates). 
It is therefore a \emph{complementary} candidate to post-quantum algebraic primitives in the native key derivation pipelines of the blockchain and symbolic commitment, where a hardness hypothesis with a different error profile is valuable.

\paragraph{Outline.} Section~\ref{sec:scheme} defines the scheme; Section~\ref{sec:asymmetry} formalizes the asymmetry; Section~\ref{sec:anchor} anchors security to \SPIP/\HFKR; Section~\ref{sec:chaos} distinguishes the proposal from chaos-based cryptography; Section~\ref{sec:levels} introduces epistemic stratification; Section~\ref{sec:taxonomy} surveys the candidate families; Section~\ref{sec:toy} presents a pilot model and an experiment on family C; Section~\ref{sec:directions} lists the priority lines and provides a summary.

\section{The Scheme}\label{sec:scheme}

Let $X$ be a compact metric space and let $\mathcal G = \{F_\theta : X\to X\}_{\theta\in\Theta}$ be a parametric family of discrete dynamical systems indexed by $\theta\in\Theta$ in a high-cardinality parameter space.

\begin{definitionx}[Key space]\label{def:keyspace}
The key space $\mathcal K\subseteq\Theta$ is the subset of parameters $\theta$ such that the iterated orbits $F_\theta^n(x_0)$ converge -- topologically or distributionally, as appropriate -- to a self-similar attractor of fractal dimension $D(\theta)\in(1,2)$, stable as $n\to\infty$.
\end{definitionx}

\begin{definitionx}[Encryption and decryption]\label{def:cipher}
For a message $m$ of length $\ell$, Alice and Bob share in advance the key $\theta\in\mathcal K$ and a public seed $x_0\in X$. The ciphertext is $c=E(m,S_\theta)$ for a masking operator $E$ (e.g.\ bitwise XOR or modular substitution), where $S_\theta=\{F_\theta^n(x_0)\}_{n=1,\dots,\ell}$. Externally, $c$ has first-order statistics indistinguishable from i.i.d.\ noise but carries multifractal correlations characteristic of $\theta$ at all higher orders. Bob, in possession of $\theta$, reconstructs $S_\theta$ in time $O(\ell\cdot\kappa)$ (with $\kappa$ the cost of one iteration of $F_\theta$, typically $O(\log^2|\theta|)$) and applies $E^{-1}$.
\end{definitionx}

The construction inverts a constitutive feature of post-Diffie--Hellman cryptography. There, the key is an algebraic object (number, vector, isogeny) whose extraction relies on a well-posed hardness assumption (factoring, discrete log, SVP/CVP, isogeny path-finding). Here, the key is a \emph{rule} -- a Turing programme -- whose recovery relies on inverse \emph{inference} of an iterated function from the sole sample of its orbits. The transition from algebraic objects to generative programs is the main architectural movement.

\section{Forward-Easy / Inverse-Hard Asymmetry}\label{sec:asymmetry}

\begin{definitionx}[Forward-easy / inverse-hard assumption]\label{def:asymmetry}
A family $\mathcal G$ satisfies the \emph{forward-easy / inverse-hard} (\textsf{FE/IH}) assumption if:
\begin{enumerate}
\item[(i)] \textbf{\Forward easy.} Given $\theta\in\mathcal K$ and seed $x_0$, $F_\theta^n(x_0)$ for $n=1,\dots,\ell$ is computable in time $O(\ell\cdot\mathrm{poly}(|\theta|))$.
\item[(ii)] \textbf{\Inverse hard.} Given only $S_\theta$ (and possibly a polynomial collection of plaintext-ciphertext pairs under a chosen-plaintext attack), recovering $\theta$ succeeds with probability at most $\negl(\lambda)$ for every probabilistic polynomial-time adversary, under standard hardness hypotheses.
\end{enumerate}
\end{definitionx}

The precision of ``intractable'' here is critical. We do not appeal to undecidability, which would be too strong -- it would make Bob's own decryption unverifiable in finite time. We appeal instead to the same kind of standard hardness hypothesis used in algebraic cryptography: the inverse problem is well-posed, verifiable, but resolvable only at super-polynomial cost for any polynomially bounded adversary.

\section{Anchoring to \SPIP and \HFKR}\label{sec:anchor}

The problem of reconstructing generative grammar from the observed orbits is partially reduced to the results recently demonstrated for a specific subclass of $\mathcal G$.

\paragraph{The hardness result of Bouke (\SPIP).} \cite{Bouke2025a} introduces the Symbolic Path Inversion Problem (\SPIP), a non-algebraic hardness hypothesis based on inverting symbolic trajectories generated by contractive affine maps with bounded rounding noise over $\mathbb{Z}^2$. \SPIP is proved simultaneously \#P-hard and PSPACE-hard under standard hypotheses; a quantum-security analysis shows that Grover-type search confers no practical advantage, due to the ambiguity of the oracle and the instability of the verification induced by rounding noise.

\paragraph{The \HFKR construction.} \cite{Bouke2025b} builds on \SPIP a first device for recovering keys by hashing symbolic trajectories into fixed-length keys and empirically confirming the fractal nature of the trajectories through the box-counting dimension ($D\approx 1.06$). The contractive affine maps over $\mathbb{Z}^2$ used by Bouke are a sub-case of contractive iterated function systems (\IFS), classical in fractal geometry since Hutchinson \cite{Hutchinson1981} and Barnsley \cite{Barnsley1988}; see family B in Section~\ref{sec:taxonomy}.

\paragraph{Positioning.} Our scheme is neither an application of \SPIP nor a variant of \HFKR. It is a voluntarily broader proposal: it asks which classes of formal writing systems are candidate cryptographic key spaces, and which existing hardness results anchor their security. In this framework, Bouke's related contractive maps are a single point in family B of our taxonomy; the other four families remain open to independent hardness analysis.

\begin{theorem}[Conservative security thesis, contractive-\IFS subclass]\label{thm:conservative}
Let $\mathcal G^*\subseteq\mathcal G$ be the subclass of contractive \IFS with integer coefficients on $\mathbb{Z}^2$ and bounded rounding noise, as covered by \cite{Bouke2025a}. Then the \textsf{FE/IH} assumption holds for $\mathcal G^*$: inverse inference of $\theta$ from $S_\theta$ inherits, by construction, the proved \#P-/PSPACE-hardness of \SPIP. Every probabilistic polynomial-time adversary therefore succeeds against the scheme on $\mathcal G^*$ with negligible advantage in $\lambda$, under the standard hypotheses of \cite{Bouke2025a}.\qed
\end{theorem}

\noindent\textbf{Open problem inside Level B.} \HFKR \cite{Bouke2025b} compresses trajectories through hashing without addressing the cryptographic problem of \emph{perceptual approximation} between distinct \IFS, i.e.\ that two distinct $\theta_1,\theta_2$ can produce attractors whose sampled orbits are close in a natural metric. We isolate this gap and identify it as a priority research line (L3, Section~\ref{sec:directions}).

\paragraph{Extended security thesis (conjectural).} For families not reducible to contractive \IFS on $\mathbb{Z}^2$, the reduction to \SPIP is not automatic. The working conjecture is that the corresponding grammatical-inference problems are at least as difficult as \SPIP, and in some cases more difficult for independent reasons: intractability of inference for context-sensitive \Lsystems \cite{BernardMcQuillan2018,Gold1967,deLaHiguera2010}, NP-hardness for cellular-automaton rule recovery \cite{Sutner1995}, and undecidability of reversibility for 2D cellular automata \cite{Kari1990}. The formal justification of this conjecture is the principal open technical problem of the paper.

\paragraph{Caveat.} \SPIP and \HFKR are very recent (May--June 2025) and have not yet undergone the years-long community vetting that solidified RSA \cite{RSA1978} or lattice schemes \cite{Regev2005} have had. An efficient reduction previously unnoticed, or an exploitable hidden structure, could reshape the picture in the next 12--24 months. For this reason, the scheme is presented as a \emph{map of a territory}, not as a device tied to a single result.

\section{Distinction from Chaos-Based Cryptography}\label{sec:chaos}

The proposal must be distinguished from chaos-based cryptography, a line that flourished in the 1990s and was reassessed by Alvarez and Li \cite{AlvarezLi2006}, who showed that many of these schemes can be deciphered by estimating the parameters of the chaotic map from some plaintext-ciphertext pairs.

Chaos-based schemes rely on exponential \emph{sensitivity to initial conditions}, but the underlying generative rule (logistic map, H\'enon map, Lorenz attractor) is a low-dimensional parametric object -- typically 1--4 real parameters -- whose estimation from observations is a tractable statistical problem. The fragility identified by Alvarez--Li is not chaos: it is parametric \emph{low-dimensionality}.

Our scheme uses, as a key, not the parameters of a single map but a \emph{generative grammar} -- a program -- whose complete specification requires a combinatorial space (production rules, ordering, conditioning) whose dimensionality grows exponentially in grammar complexity. It is the difference between estimating two real parameters and reconstructing a Turing program from samples of its output -- the central, notoriously difficult, problem of inductive program synthesis \cite{Gold1967,deLaHiguera2010}.

Multifractal statistics are, in our scheme, an \emph{authentication device}: not a security leak but the self-similar fingerprint of the key, polynomial-time verifiable by anyone holding $\theta$ and conjecturally super-polynomial for anyone not holding it. In short, Alvarez--Li applies to schemes in which an adversary estimates the parameters of a low-dimensional dynamical system; it does not apply to schemes in which the adversary must infer the generative rule of an iterated grammar in a combinatorially high-dimensional space of programs.

\section{Epistemic Stratification}\label{sec:levels}

To make the boundary between theorem, conjecture, and program explicit, we stratify the proposal into three levels. \textbf{Level A -- Operational definition.} The scheme of Section~\ref{sec:scheme} is well-defined: Alice's and Bob's algorithms can be specified in pseudo-code in a handful of lines, and a minimal toy model is a producible object (Section~\ref{sec:directions}). \textbf{Level B -- Reducible security thesis.} For the contractive-\IFS subclass $\mathcal G^*$ of Bouke \cite{Bouke2025a}, security is directly reduced to the hardness of \SPIP (Theorem~\ref{thm:conservative}). \textbf{Level C -- Research programme.} The extension to families not directly covered by Bouke (complex polynomial iteration, stochastic \Lsystems, cellular automata, expanding toral maps) is a \emph{testable conjecture}. The security claim stops at Level B, while Level C is stated as a research programme, and Level A serves as a minimal demonstrator.

The underlying operational principle is the following:

\begin{proposition}\label{prop:principle}
There exists a class of formal writing systems $\mathcal L$ such that the problem of deciding, given a sample $w_1,\dots,w_k\in\mathcal L$, whether a new word $w'$ belongs to $\mathcal L$ is in general computationally intractable for every polynomially bounded adversary that does not possess the generative grammar of $\mathcal L$.
\end{proposition}

This is not a direct consequence of G\"odel's incompleteness theorem -- which concerns non-derivability, not membership in formal languages -- but a computational variant of Rice's theorem and of classical grammatical-inference results \cite{Gold1967,deLaHiguera2010}: exact identification of a regular or context-free grammar from positive samples alone is not identifiable in polynomial time, and becomes intractable under standard hypotheses when an adversarial sampling distribution is allowed.

\section{Taxonomy of Candidate Families}\label{sec:taxonomy}

We survey five families of discrete dynamical systems that can supply the key space $\mathcal K$.

\paragraph{Selection criteria.} A family $\mathcal G$ is a candidate key space if it satisfies: \textbf{(C1)} polynomial iterability ($F_\theta^n(x_0)$ computable in $O(n\cdot\mathrm{poly}(|\theta|))$); \textbf{(C2)} high-cardinality parameter space ($|\Theta|$ grows at least exponentially in $\lambda$); \textbf{(C3)} observable self-similar output (orbits carry a stable, estimable fractal signature); \textbf{(C4)} conjecturally intractable inverse inference; \textbf{(C5)} differentiation from chaos-based, i.e.\ the parameter space is not low-dimensional real but combinatorial. The five families below satisfy (C1)--(C3) by construction and differ in their position with respect to (C4) and (C5).

\paragraph{Family A -- Complex polynomial iteration.} $F_\theta(z)=z^d+a_{d-1}z^{d-1}+\dots+a_0$ with rational coefficients; for $c$ in the Mandelbrot set, the orbit is delimited by the fractal dimension $D(c)\in(1,2)$. Family A is not directly covered by Bouke. No hardness result analogous to \SPIP exists yet; the inverse Mandelbrot/Julia problem admits partial techniques (B\"ottcher linearization, Douady--Hubbard coordinates) but no efficient reduction to a standard hardness problem. The truncated $\mathbb{Q}[z]$ is potentially vulnerable to lattice-reduction attacks at small parameter sizes; prudent use requires $d\geq 4$, coefficient height $\geq\lambda$ bits with $\lambda\geq 256$, and a proven or conjectured reduction to \SPIP or a standard equivalent. \textbf{Position: exploratory.}

\paragraph{Family B -- Iterated function systems.} A contractive \IFS is a quadruple $(X,d;\{f_i\},\{p_i\})$ with each $f_i$ a contraction and $\{p_i\}$ a probability distribution; Hutchinson's classical theorem guarantees the existence and uniqueness of an attractor $A=\bigcup_i f_i(A)$ \cite{Barnsley1988}. The subclass of contractive \IFS with integer coefficients on $\mathbb{Z}^2$ and bounded rounding noise is exactly covered by \SPIP \cite{Bouke2025a}; \HFKR \cite{Bouke2025b} confirms the fractal behavior ($D\approx 1.06$). For more general \IFS the inverse fractal problem admits approximate but not guaranteed exact reconstruction in polynomial time. The major cryptographic open problem not addressed by \HFKR is \emph{perceptual approximation}: distinct \IFS can produce attractors that are close in any natural metric, allowing an adversary that settles for a ``nearby'' grammar to obtain partial plaintext information. \HFKR sidesteps this by hashing trajectories but does not solve it. Security here requires a metric on \IFS under which ``close'' implies ``broken'', or selection of \IFS in regions of topological sensitivity. \textbf{Position: major open problem (L3, Section~\ref{sec:directions}).}

\paragraph{Family C -- Stochastic \Lsystems.} An \Lsystem is a quadruple $(V,\omega,P,\pi)$ with $V$ an alphabet, $\omega\in V^*$ an axiom, $P$ production rules, and $\pi$ a probability over rules. The turtle interpretation produces well-characterised self-similar trajectories. \Lsystem inference -- reconstructing rules from $k$ iterations -- is known to be intractable for context-sensitive \Lsystems \cite{BernardMcQuillan2018} and conjecturally intractable for stochastic context-free \Lsystems above a rule-count threshold; the hardness is \emph{independent} of \SPIP and is based on classical grammatical-inference results \cite{Gold1967,deLaHiguera2010}. Pros: $\Theta$ is fully combinatorial; two \Lsystems with distinct rules yield geometrically distinguishable strings after few iterations, therefore, the perceptual approximation is much less acute than \IFS. Cons: inference is facilitated under a chosen-iteration attack, so the scheme must commit to the iteration count $n$ used for keystream generation. \textbf{Position: priority (L1, L2, Section~\ref{sec:directions}).}

\paragraph{Family D -- Cellular automata.} A CA is $(\Sigma^{\mathbb{Z}^d},\phi_R)$ with $\phi_R$ a local map from a rule $R:\Sigma^{N(0)}\to\Sigma$. For elementary CA ($|\Sigma|=2$, $d=1$, $r=1$) inverse inference is trivial; for radius $r\geq 2$ and alphabets $|\Sigma|\geq 4$, rule reconstruction is NP-hard \cite{Sutner1995} with $|\Theta|=|\Sigma|^{|\Sigma|^{2r+1}}$, and undecidable in some 2D reversible cases \cite{Kari1990}. The multifractal signature required by Definition~\ref{def:cipher} must be verified rule-by-rule, since self-similarity emerges only for specific Wolfram Class IV rules. \textbf{Position: cautious.}

\paragraph{Family E -- Expanding toral maps and SFT.} $F_A(x)=Ax\bmod 1$ with $A\in SL_d(\mathbb{Z})$ hyperbolic, together with the SFT obtained by Markov coding of the orbits. Reconstruction of $A$ for $d\geq 3$ is a non-linear matrix-recovery problem with no reduction to a standard hardness problem; subshift inference is intractable in specific cases (non-sofic subshifts). \textbf{Position: exploratory.}

\begin{table}[t]
\centering
\caption{Candidate families against the criteria of Section~\ref{sec:taxonomy}.}
\label{tab:taxonomy}
\small
\begin{tabular}{lccccc l}
\toprule
Family & (C1) & (C2) & (C3) & (C4) & (C5) & Position \\
\midrule
A. Complex polynomial iteration & \checkmark & \checkmark & \checkmark & conj. & partial & exploratory \\
B. Contractive \IFS (Bouke $\mathbb{Z}^2$) & \checkmark & \checkmark & \checkmark & \textbf{proved} \cite{Bouke2025a} & \checkmark & open metric (L3) \\
C. Stochastic \Lsystems & \checkmark & \checkmark & \checkmark & indep.\ \cite{BernardMcQuillan2018,Gold1967} & \checkmark & priority (L1, L2) \\
D. CA, $r\geq 2$ & \checkmark & \checkmark & partial & \cite{Sutner1995,Kari1990} & \checkmark & cautious \\
E. Expanding toral maps / SFT & \checkmark & \checkmark & \checkmark & weak & \checkmark & exploratory \\
\bottomrule
\end{tabular}
\end{table}

Family B is the unique family for which security reduces to an existing hardness result, though only within the contractive-$\mathbb{Z}^2$ sub-case covered by \SPIP, and the open cryptographic problem is the metric structure on \IFS. Families A and C are the most interesting as programmatic extensions: C for an autonomous hardness argument \cite{BernardMcQuillan2018,Gold1967}, A for formal elegance but still conjectural relative to a \SPIP-analogue.

\section{A Pilot Toy Model on Family C}\label{sec:toy}

To make Level A concrete and exhibit the forward-easy / inverse-hard asymmetry on a family not covered by \HFKR, we implemented a minimal cipher on a deterministic context-free \Lsystem and ran a known-plaintext brute-force attacker against it (about 100 lines of Python, released as a reproducer).

\paragraph{Instance.} Alphabet $V=\{A,B,C,D\}$, public axiom $\omega=\texttt{A}$, $k=4$ iterations. The key is deterministic production per symbol, $\theta=\{c\mapsto r_c\}_{c\in V}$ with $r_c\in V^m$; the security parameter $\lambda$ is the right-hand-side length $m$, giving $|\Theta|=|V|^{|V|\cdot m}=2^{8m}$ deterministic rule sets. The keystream is $K=\mathrm{SHA{-}256}(s_k\,\|\,\mathsf{ctr})$ with $s_k$ the $k$-th iterate, expanded by counter mode to the message length; encryption is $c=m\oplus K$.

\paragraph{Attacker.} Known-plaintext: the adversary observes $(m,c)$, recovers the first 32 bytes of $K$, and enumerates the rule-set space, testing each candidate by recomputing the orbit-hash. This is the trivial brute-force: we use it as a \emph{lower bound} on the work any inference attack must perform, since stochastic productions (which we do not include here) and smarter attackers \cite{BernardMcQuillan2018} can only multiply or refine, not undercut, the candidate-verification step.

\begin{figure}[ht]
\centering
\includegraphics[width=0.85\linewidth]{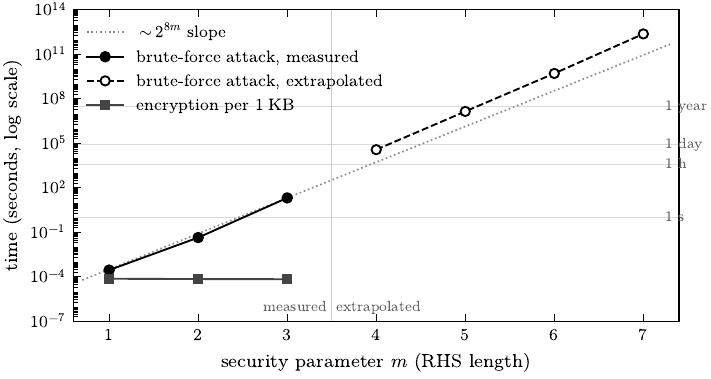}
\caption{Pilot toy model on family C. Filled circles: measured brute-force attack time for $m\in\{1,2,3\}$; hollow circles: extrapolation, dominated by the $2^{8m}$ growth of the key space. Attack time (log scale) grows exponentially in $m$; encryption time per 1\,KB (grey squares, same axis) is flat. The ratio of attack time to encryption time is about 5 orders of magnitude at $m=3$ (measured) and more than 16 at $m=7$ (extrapolated).}\label{fig:toy}
\end{figure}

\paragraph{Results.} At $m=3$ (24 key bits) the brute-force completes in $\approx 20.16$\,s after $4.93\cdot 10^6$ candidates; at $m=7$ (56 key bits, DES range) the extrapolation reaches a few times $10^{12}$\,s ($\sim 10^5$ years on the same core), while encryption stays in the 70--80\,$\mu$s/KB band. The ratio of attack time to encryption time is therefore about 5 orders of magnitude at $m=3$ (measured) and more than 16 at $m=7$ (extrapolated). The pilot achieves Level A: the asymmetry is empirically reproducible and the inverse cost grows exponentially in $\lambda$ while the upfront cost is fixed. It does \emph{not} settle Level B for family C -- which requires the formal reduction of (L2) below -- and does not cover stochastic productions, chosen-iteration attacks, or smarter inference attackers \cite{BernardMcQuillan2018}.

\section{Research Directions}\label{sec:directions}

Three lines are priority. \textbf{(L1+) Beyond the pilot}: extend Section~\ref{sec:toy} to stochastic productions, a commitment to the iteration count $n$, and smarter \Lsystem-inference attackers \cite{BernardMcQuillan2018}. \textbf{(L2) Formal reduction for family C}: formalize the hardness for stochastic context-free \Lsystems with $\geq 4$ rules independently of \SPIP, building on classical grammatical inference \cite{Gold1967,deLaHiguera2010}; an explicit \Lsystem-to-\SPIP reduction is a valid but lower priority. \textbf{(L3) Metric characterisation for family B}: define a metric on \IFS under which ``nearby attractors'' implies ``nearby keys'', identifying regions of $\Theta$ where $\theta\mapsto A_\theta$ is bi-Lipschitz -- directly the gap left open by \HFKR \cite{Bouke2025b}.

\paragraph{Summary.} To summarize: a symmetric scheme keyed by an iterated generative grammar with explicit epistemic stratification (A--C); a security reduction to Bouke's \#P-/PSPACE-hard \SPIP \cite{Bouke2025a,Bouke2025b} for the contractive-\IFS subclass on $\mathbb{Z}^2$ (Level B); a distinction from chaos-based cryptography \cite{AlvarezLi2006} with a taxonomy of five families against five criteria; and a pilot toy model on family C exhibiting the asymmetry, measured up to about 5 orders of magnitude and extrapolated to more than 16. The proposal contributes with a candidate of non-algebraic difficulty, distinct from lattices, codes, isogenies, and multivariate polynomials, as a complement to existing post-quantum primitives.

\bibliographystyle{splncs04}
\bibliography{references}

\end{document}